# Hydride Cycle Synthesis and SHS Hydrogenation of Ti-Zr-Hf-Sc Alloys: Effect of Sc Addition on Phase Formation

Jaroslav Čapek (https://orcid.org/0000-0003-3481-7812)[a]*, Anahit Aleksanyan (https://orcid.org/0000-0002-3025-7056)[b], David Bostanjyan (https://orcid.org/0009-0003-2708-6393)[c], Jan Drahokoupil (https://orcid.org/0000-0003-0855-5142)[a], Jan Pinc (https://orcid.org/0000-0001-9581-3204)[a], Andrea Školáková (https://orcid.org/0000-0002-7436-9252)[a], Davit Mayilyan (https://orcid.org/0000-0002-2899-7688)[b]*

[a] FZU – Institute of Physics of the Czech Academy of Sciences, Na Slovance 1999/2, 18200, Prague 8

[b] A.B. Nalbandyan Institute of Chemical Physics, Yerevan 0014, Armenia

[c] Institute for Physical Research, Ashtarak 0204, Armenia

* Corresponding authors: Davit Mayilyan; e-mail: davitmayilyan@gmail.com, phone: +37496247166; Jaroslav Čapek; e-mail: capekj@fzu.cz, phone: +420724805491

Anahit Aleksanyan: aleksanahit2022@gmail.com; David Bostanjyan: bostanjyandavid02@gmail.com; Jan Drahokoupil: draho@fzu.cz; Jan Pinc: pinc@fzu.cz; Andrea Školáková: skolakova@fzu.cz

## Funding statement

This research was supported by the Higher Education and Science Committee of the Republic of Armenia, in the frames of the research projects 25ICHPH-CON-I-1D and 21AG-2F059. The authors (J.Č., A.Š., J.P., J.D.) would like to thank to the Czech Science Foundation (Grant No. 26-21374S) and the Ferroic Multifunctionalities project (Project No. CZ.02.01.01/00/22_008/0004591) supported by the Ministry of Education, Youth, and Sports of the Czech Republic. and co-funded by the European Union for the financial support. Measurements of chemical composition were performed using the CzechNanoLab research infrastructure, supported by MEYS CR (LM2023051).

## Declaration of conflicting interest

The authors declared no potential conflicts of interest with respect to the research, authorship, and/or publication of this article.

## Ethical considerations

Ethical approval was not required. This work does not involve studies with human participants, their data or biological materials, or animals.

## Consent to participate

Not applicable.

## Consent for publication

Not applicable.

**Illustration preparation**

The illustrations were prepared using Matplotlib, with final adjustments performed in Adobe Photoshop.

**Author Contributions**

Jaroslav Čapek: Investigation, Data curation, Writing – review and editing; Anahit Aleksanyan: Methodology, Investigation, Data curation; David Bostanjyan: Investigation, Formal analysis, Visualization; Jan Drahokoupil: Investigation, Data curation; Jan Pinc: Investigation, Data curation; Andrea Školáková: Investigation, Data curation; Davit Mayilyan: Project administration, Writing – original draft, Writing – review and editing.

**Data availability**

The data supporting the findings of this study are available from the corresponding author upon reasonable request.

# Hydride Cycle Synthesis and SHS Hydrogenation of Ti-Zr-Hf-Sc Alloys: Effect of Sc Addition on Phase Formation

## ABSTRACT

Two four-component medium-entropy alloys, $Ti_{0.3}Zr_{0.3}Hf_{0.2}Sc_{0.2}$ and $Ti_{0.33}Zr_{0.33}Hf_{0.29}Sc_{0.05}$, were synthesized for the first time by the Hydride Cycle method and directly hydrogenated in self-propagating high-temperature synthesis mode. Both formed single-phase hexagonal α solid solutions after sintering at 1000 °C, with relative density reaching approximately 97%. Replacing 5 at.% Hf with Sc was associated with α-phase formation without detectable ω phase. Direct hydrogenation produced face-centered cubic and body-centered tetragonal hydrides, with hydrogen contents of 2.10 and 1.95 wt.%, respectively. Hydrogenation–dehydrogenation cycling restored the initial single-phase α structure, demonstrating reversible structural changes. These results demonstrate the applicability of the Hydride Cycle method for solid-state synthesis and direct SHS hydrogenation of Ti–Zr–Hf–Sc medium-entropy alloys.

## 1. INTRODUCTION

Titanium alloys are widely used engineering materials owing to their combination of low density, high specific strength, and good mechanical and corrosion resistance.[1] They are commonly classified into three major groups: α, β, and α + β alloys. Their properties are strongly influenced by their microstructure, which depends on factors such as chemical composition and thermomechanical processing. These characteristics have led to the widespread use of titanium alloys in aerospace,[2] automotive,[3,4] and biomedical applications.[3,5]

In recent years, multicomponent alloys containing several principal elements have attracted considerable attention because their properties can be tailored by combining different alloying elements. Based on their configurational entropy, these alloys are commonly classified as high-entropy alloys (HEAs), medium-entropy alloys (MEAs), or low-entropy alloys (LEAs).[6–8] Ti-based MEAs are of particular interest because the combination of multiple alloying elements can influence phase stability and microstructure, providing opportunities to develop alloys with tailored structural and functional properties.[9–11]

Metal hydrides are considered promising materials for solid-state hydrogen storage because hydrogen can be incorporated into their crystal structures, providing high volumetric hydrogen density and enabling hydrogen storage in the solid state.[12,13] Among transition-metal hydrides, Ti-based hydrides are of particular interest because of their hydrogen-storage capacity and characteristic hydrogen–metal interactions. The formation and decomposition of metal hydrides are strongly influenced by their crystal structure and chemical composition, making multicomponent alloys an attractive class of materials for investigating the relationship between composition, phase formation, and hydrogenation behavior.

Ti–Zr–Hf-based multicomponent alloys have attracted considerable interest because of their distinctive structural and mechanical properties. The Ti–Zr–Hf system exhibits a hexagonal close-packed (HCP) structure, and the addition of Sc has been investigated as a means of modifying its structural and mechanical characteristics. First-principles calculations of Sc–Ti–Zr–Hf alloys have demonstrated the stability of the HCP structure and a relatively weak temperature dependence of the lattice parameters and thermal expansion behavior.[14] Experimental studies have confirmed the formation of a single-phase HCP structure in ScTiZrHf alloys and its stability after prolonged annealing at 700°C.[15] In[16], the effect of local lattice distortions on the mechanical properties of Ti–Zr–Hf-based medium-entropy alloys was investigated by first-principles calculations. The addition of Sc to Ti–Zr–Hf was also reported to affect its mechanical properties, with calculations indicating changes in the deformation behavior compared with the unalloyed Ti–Zr–Hf system.[17] Experimental studies of TiZrHf, TiZrHfSc, TiZrHfY, and TiZrHfScY alloys demonstrated the formation of HCP phases, while Sc addition was associated with changes in their strength and ductility.[18] These studies demonstrate that Sc is an effective alloying addition for modifying the structure and properties of Ti–Zr–Hf-based multicomponent alloys.

In the previous study of the Ti–Zr–Hf system, the formation of the ω phase was investigated in detail.[19] The ω phase has a hexagonal crystal structure with space group P6/mmm and can influence the mechanical properties of Ti-based alloys, particularly their strength and ductility. Although its formation is not always detrimental, controlling the α/ω phase balance is important for tailoring alloy properties. It was demonstrated that the ω phase extends across the entire Ti–Zr–Hf concentration triangle, with the partitioning of Ti, Zr, and Hf between its two crystallographic sites established from neutron and X-ray diffraction data.

Conventional methods for producing multicomponent alloys, including arc or induction melting, casting, heat treatment, sintering, mechanochemical processing, and powder metallurgy, generally involve substantial energy consumption and, in many cases, require specialized equipment.[15,20–22] For refractory multicomponent alloys, the high melting temperatures of the constituent elements make conventional melting-based approaches particularly energy-intensive. Therefore, the development of alternative synthesis methods requiring lower energy input is of considerable interest for the production of such alloys.

The non-conventional “Hydride Cycle” (HC) method for alloy production was developed at the institution identified in the cited publications.[23,24] The method is based on the use of corresponding metal hydrides as precursor materials for alloy synthesis. The HC method offers several important advantages, including low energy consumption, simple equipment, and short alloy formation time. Detailed insights into the principles and conditions for forming Ti-based alloys and intermetallic compounds by the HC method have been provided in earlier works.[25–28]

The present study focuses on the Hydride Cycle synthesis of $Ti_{0.3}Zr_{0.3}Hf_{0.2}Sc_{0.2}$ and $Ti_{0.33}Zr_{0.33}Hf_{0.29}Sc_{0.05}$ medium-entropy alloys, the effect of Sc addition on their phase formation, and their hydrogenation by self-propagating high-temperature synthesis.

# 2. MATERIALS AND METHODS

The HC method employed in this work consists of four main stages: (i) synthesis of the required metal hydride precursor powders by the SHS method; (ii) mixing of the hydride and metal powders according to the target alloy composition; (iii) cold isostatic pressing (CIP) of the powder mixture; and (iv) vacuum dehydrogenation–sintering, combining hydrogen removal with alloy formation through solid-state diffusion. The obtained alloys were subsequently hydrogenated by the SHS method.

In this study, $TiH_2$, $ZrH_2$, $HfH_{2.13}$, and $ScH_{1.65}$ metal hydrides were synthesized by the SHS method. Titanium, zirconium, hafnium, and scandium powders with a purity of 99.8% and particle sizes below 50 μm were used as starting materials. The experiments were performed in a constant-pressure reactor equipped with gas inlet and outlet systems, a vacuum processing system, and an electrical device for local combustion initiation. The hydrogen pressure during hydride synthesis ranged from 1 to 3 MPa (Table 1).

For the synthesis of $Ti_{0.3}Zr_{0.3}Hf_{0.2}Sc_{0.2}$ and $Ti_{0.33}Zr_{0.33}Hf_{0.29}Sc_{0.05}$ alloys, the metal hydride powders were weighed and mixed in the required proportions. The resulting powder mixtures were compacted into cylindrical tablets with a diameter of 10–20 mm and a height of 20–25 mm at room temperature by CIP, using a pressing force of 150–400 kN. Dehydrogenation–sintering was performed in a specialized vacuum reactor equipped with gas supply and discharge and vacuum systems. Temperature was measured using platinum–platinum-rhodium thermocouples, while the computer-controlled reactor system was used to record temperature and process kinetics. Dehydrogenation–sintering was performed at a vacuum pressure of 0.1 Pa and a temperature of 1000°C, above the thermal decomposition temperatures of the hydrides. The complete process, including heating to the maximum temperature, holding, and cooling, was completed within 3–4 h. For subsequent SHS hydrogenation, the alloys were synthesized using a pressing force of 250 kN.

The phase composition and crystal structure of the synthesized Ti–Zr–Hf–Sc alloys were analyzed by powder X-ray diffraction (XRD) using a Rigaku MiniFlex 600 diffractometer with Cu $K\alpha_1$ radiation ($\lambda$ = 0.15418 nm). Diffraction patterns were recorded over the $2\theta$ range of 20°–90° with a step size of 0.01°. Phase identification was performed using diffraction databases, followed by quantitative phase analysis and crystal-structure refinement by the Rietveld method using MDI Jade 5.0 software and the JCPDS PCPDFWIN v. 2.3 and International Centre for Diffraction Data 2021 databases. Differential thermal analysis (DTA) of the synthesized hydride powders was performed using a Q-1500 derivatograph to examine their thermal decomposition behavior. For those analyses the samples were placed in alumina crucibles and heated at a rate of 20°C/min to 1000°C in an argon atmosphere. The hydrogen content of the synthesized hydrides was determined by chemical analysis involving pyrolysis at 1000°C followed by oxidation of the decomposition products in a dry oxygen flow. The densities of the synthesized alloys were measured by hydrostatic weighing based on Archimedes’ principle using a ViBRA HTDK balance. The theoretical density of each alloy was calculated from its chemical composition and crystallographic unit-cell volume using the lattice parameters determined from XRD analysis. The microstructure and elemental distribution were studied using an FEI Quanta 3D FEG scanning electron microscope equipped with an EDAX Apollo 40 energy-dispersive X-ray spectrometer. For those analyses, the samples were prepared in the standard metallographic way, particularly by wet grinding on P400 – P4000 SiC sandpapers following polishing on a 1μm diamond suspension and chemomechanical final polishing using colloidal silica. Porosity, particularly pore distribution, size and shape were characterized by X-ray computed tomography (μCT) using a Zeiss Xradia 610 Versa system at a voxel size of 1.43 and 1.46 μm for the alloy containing 20 at.% and 5 at.% Sc respectively. Mechanical performance was tested by means of Vickers microhardness HV2 (load of 19.61 N, dwell 13 s) using a Struers Duramin 2 microhardness tester.

# 3. RESULTS AND DISCUSSION

## 3.1 Synthesis of precursor hydrides

For the synthesis of $Ti_{0.3}Zr_{0.3}Hf_{0.2}Sc_{0.2}$ and $Ti_{0.33}Zr_{0.33}Hf_{0.29}Sc_{0.05}$ alloys by the HC method, the initial Ti, Zr, Hf, and Sc hydrides were synthesized by the SHS method. Their formation characteristics, hydrogen content, crystal structures, and thermal decomposition behavior were investigated. Table 1 summarizes the combustion temperatures ($T_{comb}$), hydrogen contents, dissociation temperatures ($T_{diss}$), crystal structures, and lattice parameters of the synthesized hydrides.

The combustion temperatures of the starting metals in hydrogen ranged from 340 to 1050°C. Scandium exhibited the highest combustion temperature (1050°C), whereas the lowest value was observed for titanium (340°C). The minimum hydrogen pressure required to achieve the maximum hydrogen content in the synthesized hydrides was 1 MPa for Ti and Zr and 2 MPa for Hf and Sc. Further increases in hydrogen pressure did not increase the hydrogen content. Among the synthesized hydrides, $TiH_2$ exhibited the highest hydrogen content (4.04 wt.%), whereas $HfH_{2.13}$ had the lowest value (1.19 wt.%).

XRD analysis revealed face-centered cubic (FCC) phases in the Ti and Sc hydrides and body-centered tetragonal (BCT) phases in the Zr and Hf hydrides. The corresponding crystal lattice parameters were determined from the XRD data and are summarized in Table 1.

The thermal decomposition behavior of the initial hydrides was investigated to determine the temperature range appropriate for the dehydrogenation–sintering stage of the HC process. Since complete dehydrogenation of the compacted hydride mixture is required before alloy formation, the selected temperature should exceed the dissociation temperatures of the constituent hydrides. The DTA curve of $HfH_{2.13}$ exhibited two endothermic peaks at 480 and 830°C. Ti and Zr hydrides also exhibited two endothermic peaks, with dissociation temperatures ranging from approximately 450 to 820°C (Table 1). $ScH_{1.65}$ showed the highest observed dissociation temperature, with a single endothermic peak at 945°C. Based on these results, 1000°C was selected as the dehydrogenation–sintering temperature, providing a temperature above the observed dissociation temperatures of all constituent hydrides.

**Table 1. Characteristics of the initial hydrides**

| Metal | Hydrogen pressure, MPa | $T_{\text{comb}}$, °C | Hydride | H content, wt.% | Crystal structure | Lattice parameters, nm | $T_{\text{diss}}$, °C |
|---|---|---|---|---|---|---|---|
| Ti | 1.0(02) | 340(5) | $TiH_2$ | 4.04(8) | FCC | $a$ = 0.4431(17) | 480(2), 620(3) |
| Zr | 1.0(02) | 430(6) | $ZrH_2$ | 2.16(4) | BCT | $a$ = 0.3495(13)<br>$c$ = 0.4463(17) | 450(2), 820(4) |
| Hf | 2.0(04) | 370(6) | $HfH_{2.13}$ | 1.19(2) | BCT | $a$ = 0.4911(19)<br>$c$ = 0.4505(17) | 480(2), 830(4) |
| Sc | 2.0(04) | 1050(16) | $ScH_{1.65}$ | 3.57(7) | FCC | $a$ = 0.4789(18) | 945(5) |

## 3.2 Alloy synthesis

The compacted mixtures of the initial hydrides were subjected to dehydrogenation–sintering at 1000°C in vacuum, as described in the Materials and Methods section. During heating, the hydrides decompose with hydrogen release, while the resulting metal phases undergo solid-state diffusion and alloy formation. The overall alloy formation process can be represented by the schematic reactions given in Eqs. (1) and (2). The sequence of phase transformations accompanying dehydrogenation of the compacted hydride mixture is schematically represented by Eq. (3).

$$0.3TiH_2 + 0.3ZrH_2 + 0.2HfH_{2.13} + 0.2ScH_{1.65} \rightarrow Ti_{0.3}Zr_{0.3}Hf_{0.2}Sc_{0.2} + H_2\uparrow \tag{1}$$

$$0.33TiH_2 + 0.33ZrH_2 + 0.29\,HfH_{2.13} + 0.05ScH_{1.65} \rightarrow Ti_{0.33}Zr_{0.33}Hf_{0.29}Sc_{0.05} + H_2\uparrow \tag{2}$$

$$\begin{gathered} TiH_2(FCC) + ZrH_2(BCT) + HfH_{2.13}(BCT) + ScH_{1.65}(FCC) \\ \rightarrow Ti(HCP) + Zr(HCP) + Hf(HCP) + Sc(HCP) \\ \rightarrow Ti(BCC) + Zr(BCC) + Hf(HCP) + Sc(HCP) \rightarrow TiZrHfSc(HCP) \end{gathered} \tag{3}$$

The HC process involves several factors that promote solid-state alloy formation. Hydrogen acts as a temporary alloying element, and its incorporation and subsequent removal can modify the phase state and kinetics of phase transformations in Ti-based materials. During vacuum dehydrogenation–sintering, decomposition of the initial hydrides produces highly reactive and defect-rich metal phases, facilitating atomic mobility and solid-state interdiffusion. In addition, the high brittleness of the SHS-derived hydrides promotes particle fracture during CIP, resulting in fine particles with increased contact area and reduced diffusion distances between the constituent elements. The relatively small crystallite size of the hydrides, approximately 20–80 nm, provides a high density of crystallite boundaries that can facilitate atomic diffusion.[23]

The combined effects of hydride decomposition, particle refinement, defect formation, and enhanced interparticle contact promote solid-state diffusion and alloy formation during dehydrogenation–sintering. The melting temperatures of Ti, Zr, Hf, and Sc are approximately 1670, 1854, 2233, and 1541°C, respectively, all substantially higher than the 1000°C synthesis temperature used in the present study. Thus, the formation of Ti–Zr–Hf–Sc alloys occurs in the solid state without a melting step and with lower energy requirements than conventional melting-based processing.

## 3.3 Phase formation

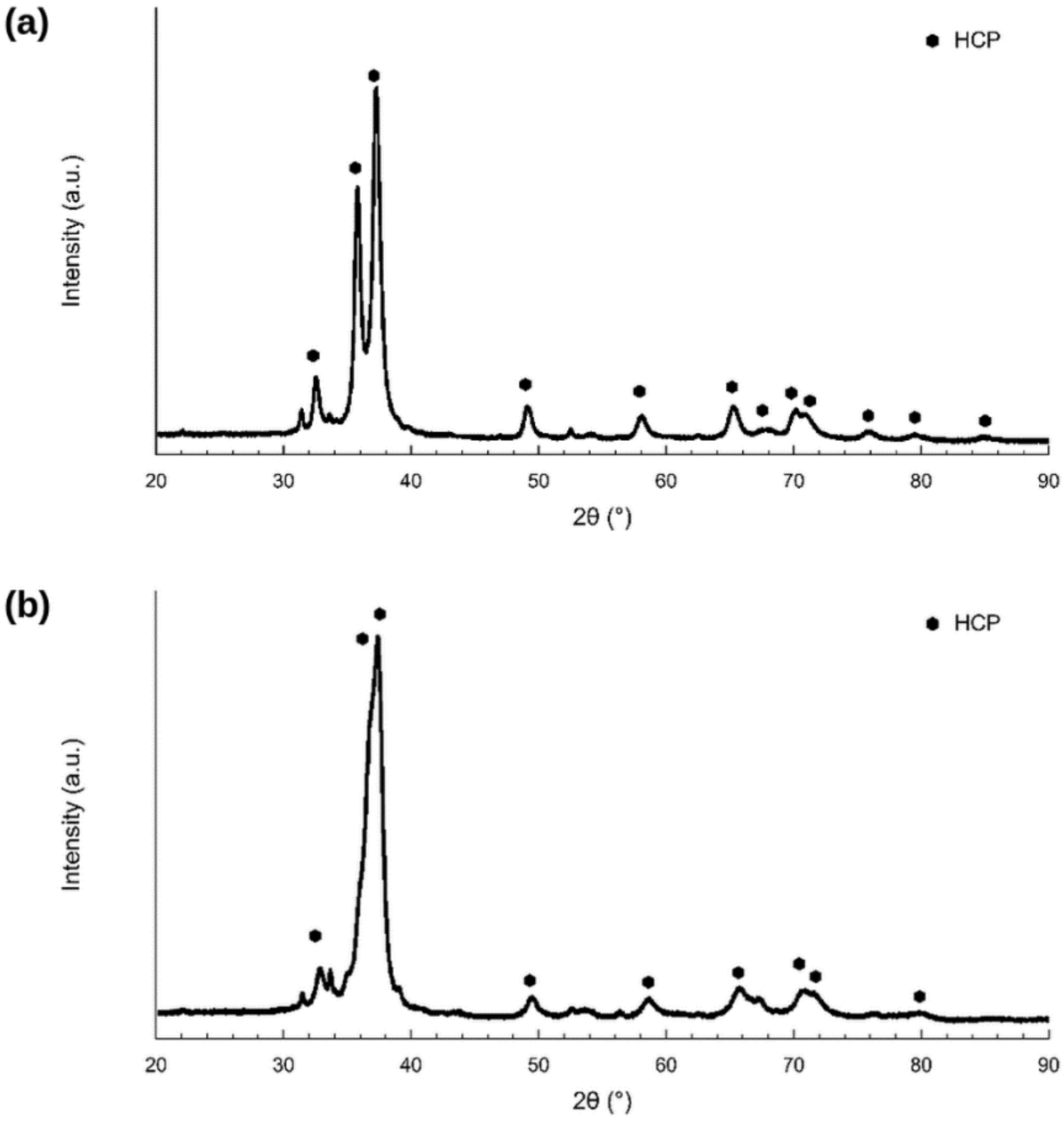

**Fig. 1.** X-ray diffraction patterns of the $Ti_{0.3}Zr_{0.3}Hf_{0.2}Sc_{0.2}$ (a) and $Ti_{0.33}Zr_{0.33}Hf_{0.29}Sc_{0.05}$ (b) alloys.

Two series of compact alloys with compositions $Ti_{0.3}Zr_{0.3}Hf_{0.2}Sc_{0.2}$ and $Ti_{0.33}Zr_{0.33}Hf_{0.29}Sc_{0.05}$ were synthesized. X-ray diffraction analysis of both synthesized alloys revealed predominantly an HCP structure (Figure 1). Although weak additional diffraction peaks were observed, they could not be reliably assigned to any additional crystalline phase.

SEM imaging and EDS analyses (Figure 2) revealed compositional inhomogeneities in the compacted alloys. The elemental maps and point analyses also indicated localized regions enriched in Zr, Hf, and Sc. These observations suggest microscale compositional segregation within the material. However, the available SEM–EDS results do not establish whether the compositionally distinct regions correspond to different crystallographic phases, and the predominant HCP structure identified by XRD remains the principal phase assignment. The elemental distribution also suggests that Sc is not uniformly distributed in the alloy containing 5 at.% Sc.

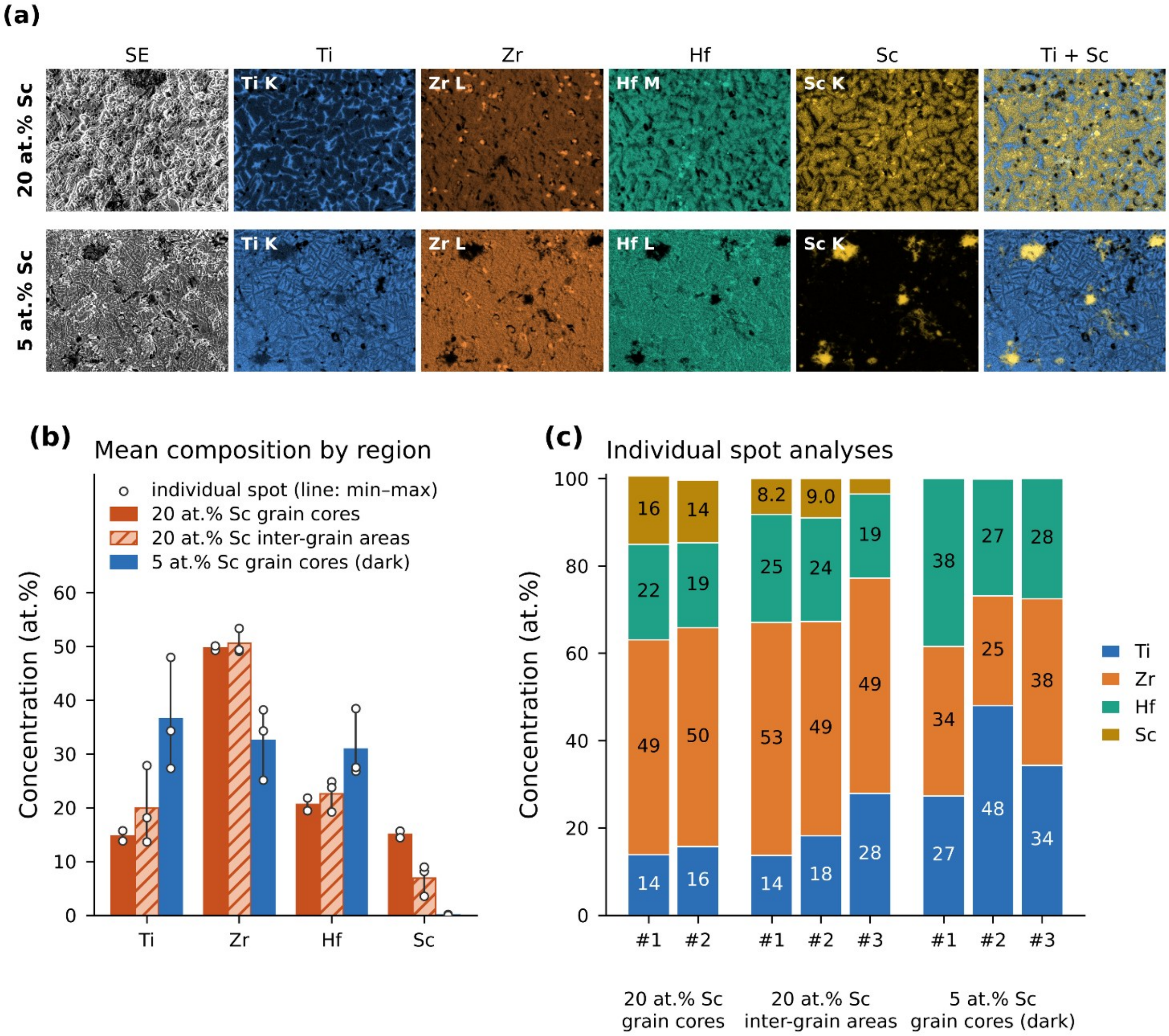

**Fig. 2.** SEM images and EDS elemental maps and point analysis of the synthesized alloys.

The SEM-EDS maps are used for qualitative comparison of the chemical inhomogeneities within each sample; differences in color intensity between the two samples cannot be interpreted quantitatively. Furthermore, the narrow width of some regions limited the reliability of point analyses. For the alloy containing 5 at.% Sc those regions were even too thin for the SEM-EDS point analysis. Therefore, the EDS results are interpreted qualitatively and do not provide a reliable quantitative determination of the local compositions. Since the concentrations of the constituent elements range from 5 to 33%, the alloys meet the commonly used compositional criterion for MEAs. Their calculated configurational entropies are $1.37R$ for $Ti_{0.3}Zr_{0.3}Hf_{0.2}Sc_{0.2}$ and $1.24R$ for $Ti_{0.33}Zr_{0.33}Hf_{0.29}Sc_{0.05}$, respectively, both within the medium-entropy range.[6]

Table 2 summarizes the phase composition, lattice parameters, and density of the alloys synthesized at pressing forces of 150, 250, and 400 kN. Variation of the pressing force did not change the identified phase composition but affected the alloy density. The lattice parameters varied only slightly with pressing force, with a maximum relative variation of 0.64%. Increasing the pressing force from 150 to 400 kN increased the relative density by 4.3 percentage points for the 20 at.% Sc alloy, compared with 1.2 percentage points for the 5 at.%

Sc alloy. This difference indicates that the effect of compaction pressure on densification depends on alloy composition. At identical pressing forces, the theoretical density of the 5 at.% Sc alloy was approximately 16–18% higher than that of the 20 at.% Sc alloy, reflecting the compositional dependence of the theoretical density. The highest relative density, approximately 97%, was achieved for the $Ti_{0.3}Zr_{0.3}Hf_{0.2}Sc_{0.2}$ alloy at the highest pressing force. The three-dimensional pore distribution in the synthesized compacts was investigated by micro-computed tomography (μ-CT). The reconstructed volumes are shown in Figure 3, while the quantitative pore characteristics obtained from the μ-CT datasets are summarized in Figure 4. The measured pore volume fractions were 7.8 vol.% for the alloy containing 20 at.% Sc and 14.4 vol.% for the alloy containing 5 at.% Sc. Despite its lower total porosity, the 20 at.% Sc alloy contained approximately three times as many detected pores as the 5 at.% Sc alloy. The pores in the higher-Sc alloy were generally smaller and more spherical, whereas the lower-Sc alloy exhibited a broader pore-size distribution and a greater proportion of less spherical pores.

The porosity values obtained by μ-CT differ from those estimated from the bulk density measurements. This discrepancy may be related to differences in the measurement principles and the volumes of material examined. In particular, μ-CT detects both open and closed pores, while open pores may not be accounted for by the Archimedes method, depending on the measurement procedure. In addition, the relatively small volumes examined by μ-CT may not fully represent the bulk material if the pore distribution is heterogeneous. Therefore, the two methods provide complementary information on the porosity of the synthesized compacts, and the differences between their results should be considered when interpreting the measured pore fractions.

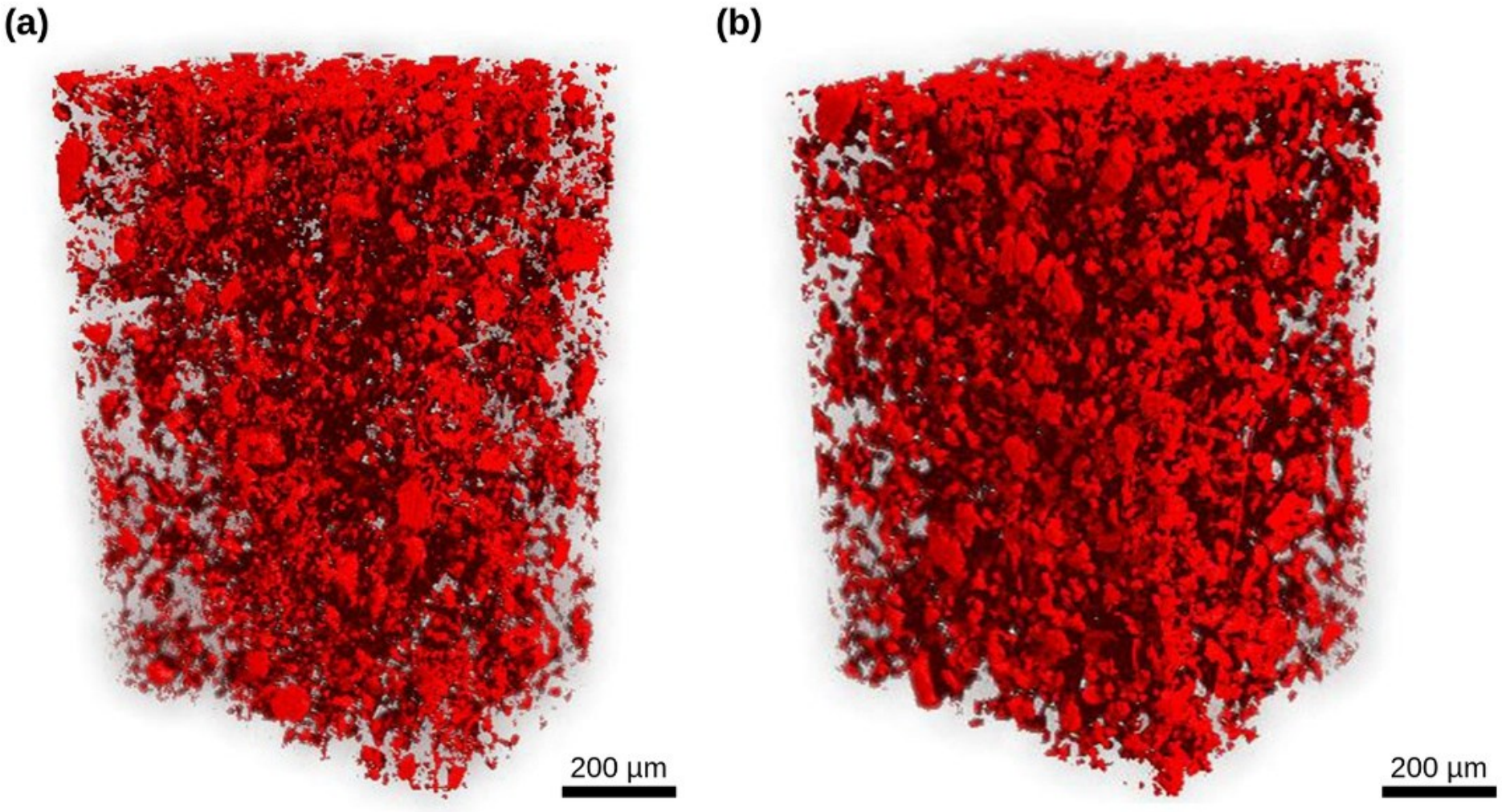

**Fig. 3.** Three-dimensional μ-CT reconstructions showing the pore distribution in the synthesized alloys: (a) 20 at.% Sc; (b) 5 at.% Sc.

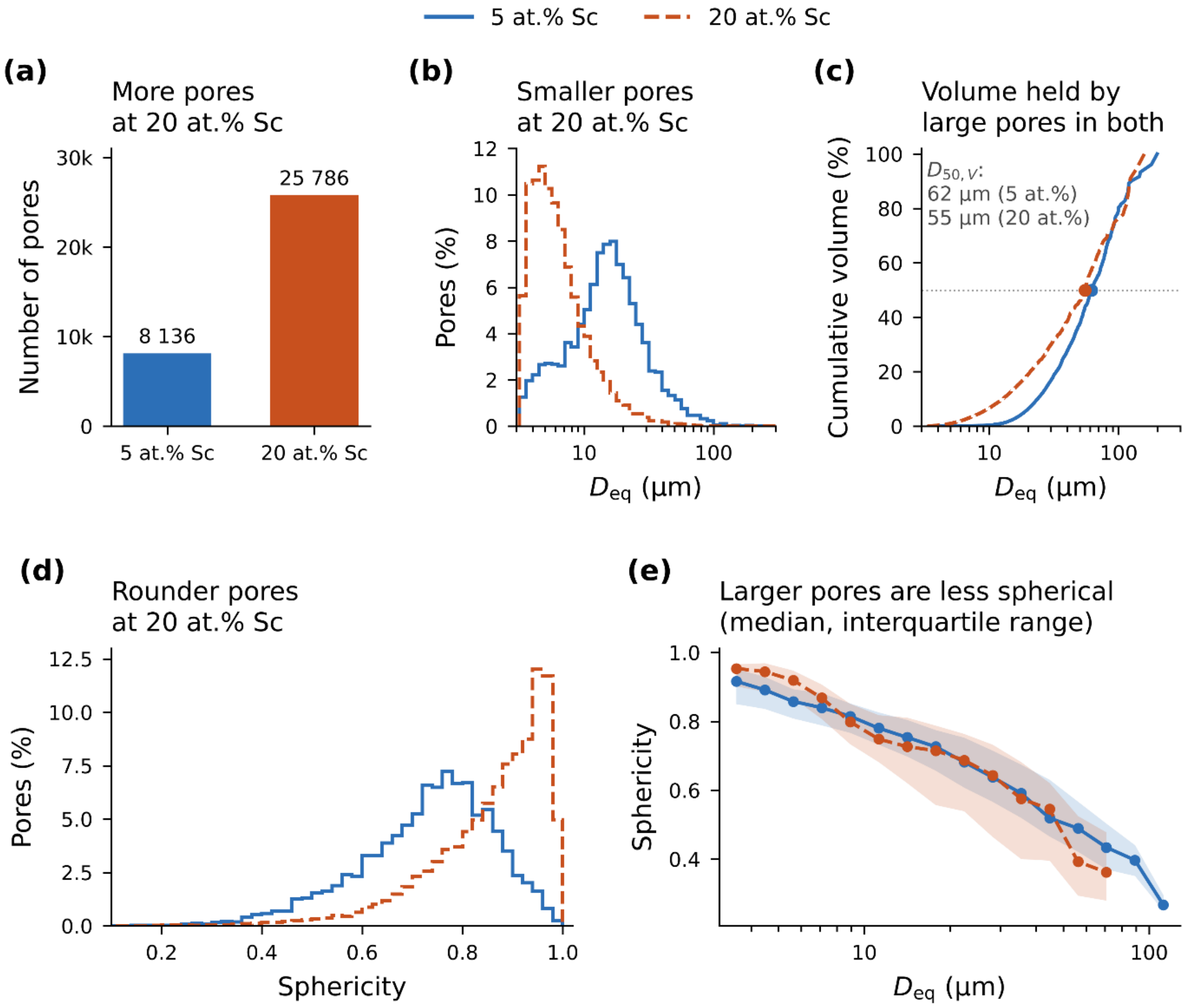

**Fig. 4.** Quantitative porosity characteristics of the investigated alloys determined by μ-CT (pores ≥ 9 voxels; voxel size 1.43 and 1.46 μm respectively).

At identical pressing forces, increasing the Sc content from 5 to 20 at.% increased the $a$ and $c$ parameters by 0.13–0.60% and 0.10–0.74%, respectively. The corresponding increase in the calculated HCP unit-cell volume was approximately 0.35–1.65%. This lattice expansion is consistent with the larger atomic radius of Sc (0.164 nm) compared with those of Ti (0.149 nm), Zr (0.1585 nm), and Hf (0.159 nm). The composition-weighted average atomic radius is 0.1558 nm for the 5 at.% Sc alloy and 0.1569 nm for the 20 at.% Sc alloy, corresponding to an increase of approximately 0.68%, when the Sc content is increased from 5 to 20 at.%. In comparison, varying the pressing force from 150 to 400 kN produced changes of no more than 0.49% in a and 0.64% in $c$ for the 20 at.% Sc alloy, while the corresponding changes for the 5 at.% Sc alloy were 0.18% and 0.03%, respectively. Thus, variation of the pressing force produced only small changes in the HCP lattice parameters. The calculated $c/a$ ratios remained within 1.575–1.583 for both compositions, indicating that the Sc-induced lattice expansion was not accompanied by a pronounced change in the axial ratio of the HCP structure. Thus, variation of the pressing force produced only small changes in the HCP lattice parameters. These changes may be associated with differences in densification and microstructural evolution during sintering, which can influence diffusion and the development of the final material structure. However, the precise origin of the observed variations cannot be established from the present results.

**Table 2. Characteristics of the synthesized alloys**

| Chemical composition | Phase | Lattice parameters, nm | Pressing force, kN | Density, $g/cm^3$ | Theoretical density, $g/cm^3$ | Relative density, % |
|---|---|---|---|---|---|---|
| $Ti_{0.3}Zr_{0.3}Hf_{0.2}Sc_{0.2}$ | HCP | $a$=0.31702(12), $c$=0.500145(19) | 150(0.6) | 6.1187(6) | 6.593 | 92.8 |
| $Ti_{0.3}Zr_{0.3}Hf_{0.2}Sc_{0.2}$ | HCP | $a$=0.317618(12), $c$=0.502036(19) | 250(1) | 6.2558(6) | 6.543 | 95.6 |
| $Ti_{0.3}Zr_{0.3}Hf_{0.2}Sc_{0.2}$ | HCP | $a$=0.31856(12), $c$=0.50333(19) | 400(1.6) | 6.3029(6) | 6.488 | 97.1 |
| $Ti_{0.33}Zr_{0.33}Hf_{0.29}Sc_{0.05}$ | HCP | $a$=0.316622(12), $c$=0.499637(19) | 150(0.6) | 7.096(7) | 7.649 | 92.8 |
| $Ti_{0.33}Zr_{0.33}Hf_{0.29}Sc_{0.05}$ | HCP | $a$=0.315734(12), $c$=0.499785(19) | 250(1) | 7.1496(7) | 7.690 | 93.0 |
| $Ti_{0.33}Zr_{0.33}Hf_{0.29}Sc_{0.05}$ | HCP | $a$=0.31719(17), $c$=0.49965(3) | 400(1.6) | 7.1633(7) | 7.622 | 94.0 |

The influence of the processing parameters on phase formation was also examined. Under the investigated conditions, the thermal conditions, particularly the maximum temperature and holding time, determined the formation of the single-phase HCP structure, whereas the pressing force and heating rate had comparatively small effects on the resulting phase composition. A single-phase HCP structure was achieved at a synthesis temperature of 1000°C with a holding time of 60 min.

The phase stability of the obtained $Ti_{0.3}Zr_{0.3}Hf_{0.2}Sc_{0.2}$ and $Ti_{0.33}Zr_{0.33}Hf_{0.29}Sc_{0.05}$ alloys was investigated by vacuum annealing at 500–1000°C for 1–2 h. Both alloys retained the single $\alpha$-phase after annealing, with no detectable change in phase composition over the investigated temperature and annealing ranges.

### 3.4 Concentration triangle

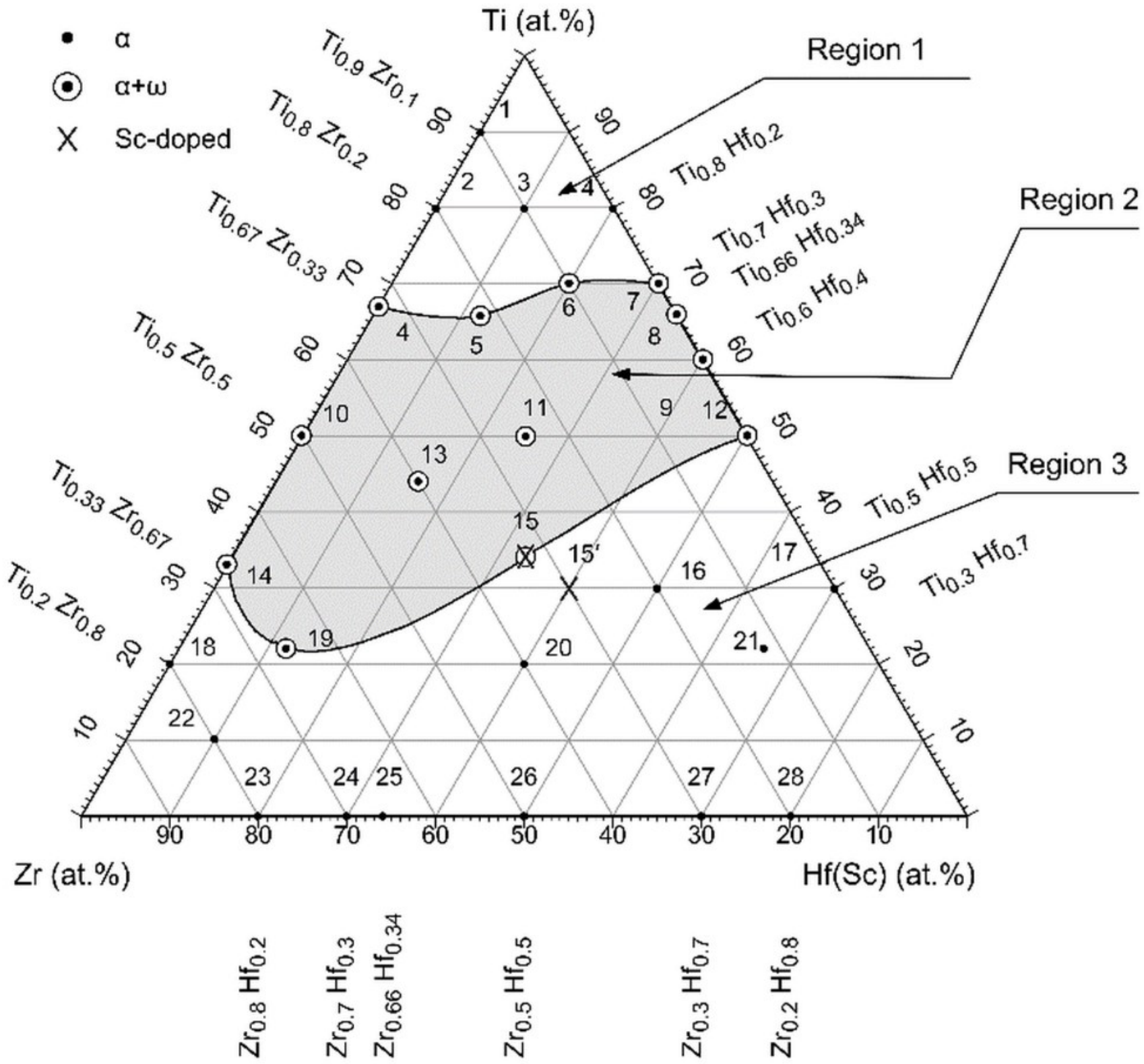

**Fig. 5.** Concentration triangle of the Ti-Zr-Hf (Sc) system at room temperature. The sample numbers represent the sample numbers from the study of the Ti-Zr-Hf system as reported in Ref.[19].

The concentration triangle of the Ti–Zr–Hf(Sc) system is shown in Figure 5. It is based on the concentration triangle established in the previous study of Ti–Zr–Hf alloys synthesized by the HC method,[19] which revealed single-phase α and two-phase α + ω regions. The ternary $Ti_{0.33}Zr_{0.33}Hf_{0.34}$ composition corresponds to point 15, located near the boundary between the two-phase α + ω Region 2 and single-phase α Region 3. In the present study, partial substitution of Hf by Sc in this composition resulted in $Ti_{0.33}Zr_{0.33}Hf_{0.29}Sc_{0.05}$, which remains at point 15 because the Ti and Zr concentrations are unchanged. A higher Sc substitution level resulted in $Ti_{0.3}Zr_{0.3}Hf_{0.2}Sc_{0.2}$, corresponding to point 15′ within single-phase α Region 3.

The previous study demonstrated that the ω-phase in the Ti–Zr–Hf system is associated with a specific ordering of the constituent atoms over two symmetrically nonequivalent crystallographic sites.[19] The present results show that replacing only 5 at.% Hf with Sc in the $Ti_{0.33}Zr_{0.33}Hf_{0.34}$ composition results in the formation of the α-phase without detectable formation of the ω-phase. Thus, even a small Sc addition can modify the phase stability and shift the boundary between the α + ω and single-phase α regions. The observed suppression of the ordered ω-phase in favor of the α solid solution may be interpreted in terms of changes in atomic ordering and configurational entropy. The ordered ω-phase has a more specific atomic site occupation than the disordered α solid solution; therefore, Sc substitution may favor the latter by increasing the configurational contribution to the free energy.

### 3.5 Hydrogenation of alloys

The hydrogenation of $Ti_{0.3}Zr_{0.3}Hf_{0.2}Sc_{0.2}$ and $Ti_{0.33}Zr_{0.33}Hf_{0.29}Sc_{0.05}$ alloys was investigated in SHS mode. The compact alloys interacted directly with hydrogen, without prior crushing or mechanical treatment, forming hydrides containing 2.10 and 1.95 wt.% hydrogen, respectively, according to the reactions given in Eqs. (4) and (5). This demonstrates that the HC-synthesized compact alloys can be directly hydrogenated by SHS.

$$Ti_{0.3}Zr_{0.3}Hf_{0.2}Sc_{0.2} + H_2 \rightarrow Ti_{0.3}Zr_{0.3}Hf_{0.2}Sc_{0.2}H_{1.85} \quad (4)$$

$$Ti_{0.33}Zr_{0.33}Hf_{0.29}Sc_{0.05} + H_2 \rightarrow Ti_{0.33}Zr_{0.33}Hf_{0.29}Sc_{0.05}H_{1.97} \quad (5)$$

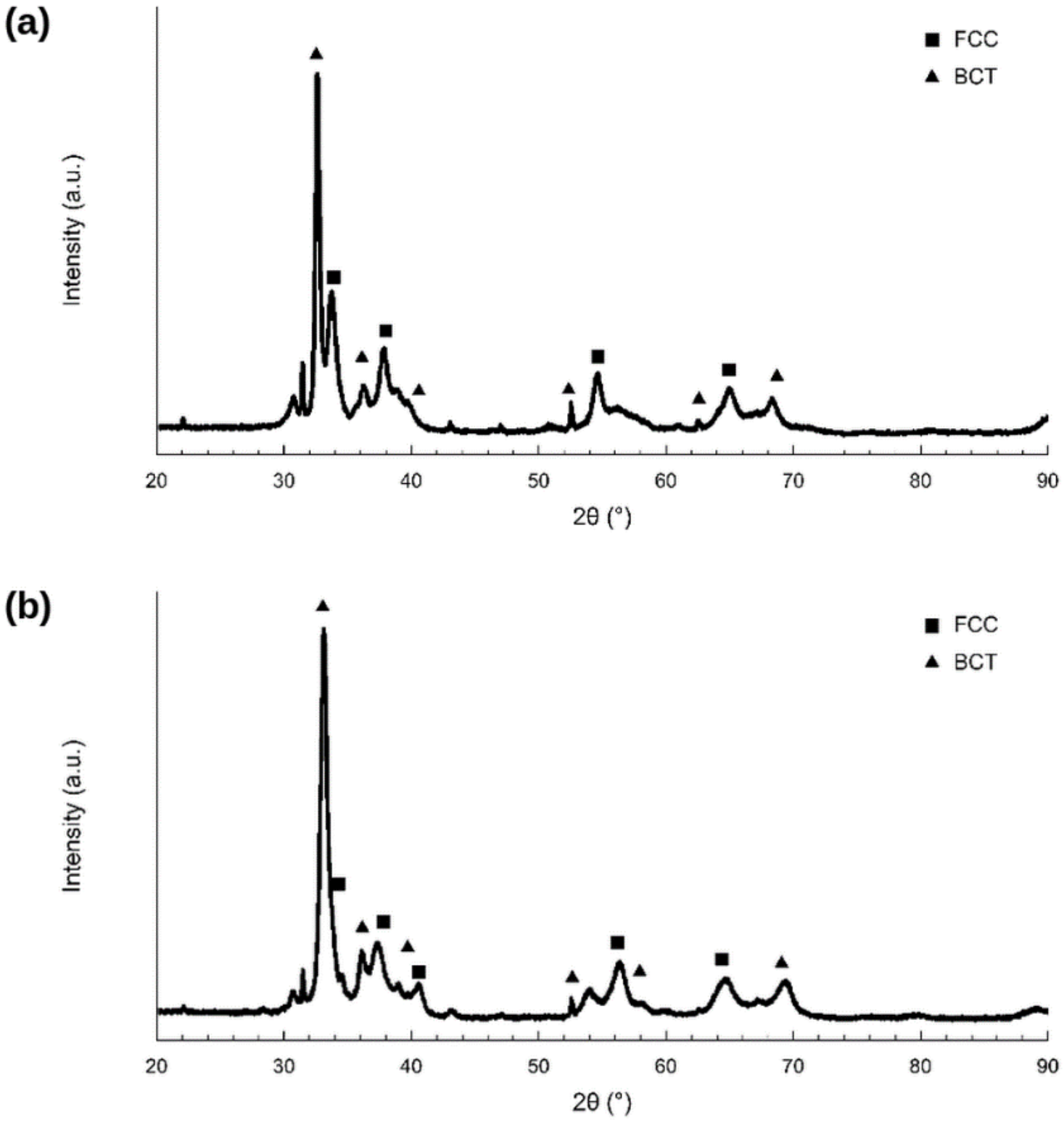

**Fig. 6.** X-ray diffraction patterns of the $Ti_{0.3}Zr_{0.3}Hf_{0.2}Sc_{0.2}H_{1.85}$ (a) and $Ti_{0.33}Zr_{0.33}Hf_{0.29}Sc_{0.05}H_{1.97}$ (b) hydrides.

XRD phase analysis revealed BCT and FCC structures in both hydrogenated alloys. The corresponding XRD patterns are presented in Figure 6, and the lattice parameters are summarized in Table 3. The coexistence of FCC and BCT hydride phases in both multicomponent hydrides is consistent with the crystal structures of the constituent binary hydrides, with $TiH_2$ and $ScH_{1.65}$ exhibiting FCC structures and $ZrH_2$ and $HfH_{2.13}$ exhibiting BCT structures. Compared with the initial HCP alloys, the BCT phase exhibited an increase in the $a$ parameter by 6.8% and 8.0% and a decrease in the $c$ parameter by 7.0% and 10.8% for the 20 and 5 at.% Sc compositions, respectively. Consequently, the $c/a$ ratio decreased from 1.581 and 1.583 in the initial HCP alloys to 1.376 and 1.308 in the corresponding BCT hydrides, indicating pronounced anisotropic lattice distortion associated with the HCP-to-BCT transformation. The BCT $c/a$ ratio was about 5.2% higher for the 20 at.% Sc alloy than for the 5 at.% Sc alloy, indicating a composition-dependent change in the tetragonal lattice geometry. The influence of Sc addition was also reflected in the lattice parameters of the hydride phases. Increasing the Sc content from 5 to 20 at.% resulted in a slight decrease in the BCT $a$ parameter by 0.50%, accompanied by an increase in $c$ by 4.73%, while the corresponding unit-cell volume increased by about 3.7%. In the FCC phase, the lattice parameter decreased by only 0.39%, corresponding to a 1.15% decrease in the cubic unit-cell volume. These results show that Sc substitution has a more pronounced effect on the tetragonal BCT lattice, particularly on its $c$ parameter, than on the FCC lattice parameter.

Repeated hydrogenation–dehydrogenation cycling resulted in the recovery of the initial single-phase α-structure, demonstrating reversible changes in the crystal structure during hydrogen uptake and release.

The effect of hydrogen pressure on the SHS hydrogenation of both alloys was also investigated. Under the investigated conditions, a hydrogen pressure of 2 MPa was sufficient to achieve the maximum hydrogen content for both compositions. At this pressure, the measured hydrogen contents were 2.10 and 1.95 wt.% for the 20 and 5 at.% Sc alloys, respectively. Thermograms of the combustion process in hydrogen at 2 MPa are presented in Figure 7. With increasing hydrogen pressure from 0.5 to 3 MPa, the combustion temperatures of the studied alloys ranged from approximately 450 to 730°C. These temperatures are comparable to the combustion temperatures of the constituent metals in hydrogen, consistent with hydrogenation of the multicomponent alloys proceeding in the same SHS combustion mode.

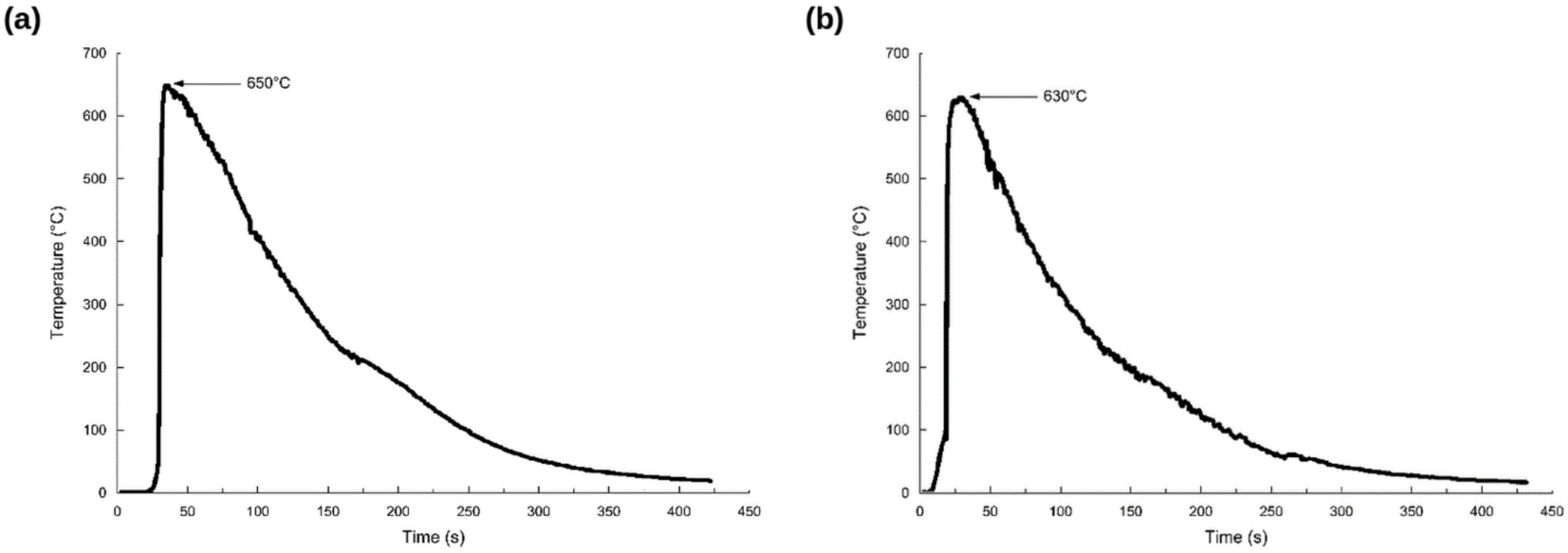

**Fig. 7.** Thermograms of the $Ti_{0.3}Zr_{0.3}Hf_{0.2}Sc_{0.2}$ (a) and $Ti_{0.33}Zr_{0.33}Hf_{0.29}Sc_{0.05}$ (b) alloys combustion process in hydrogen in SHS mode under a hydrogen pressure of 2 MPa.

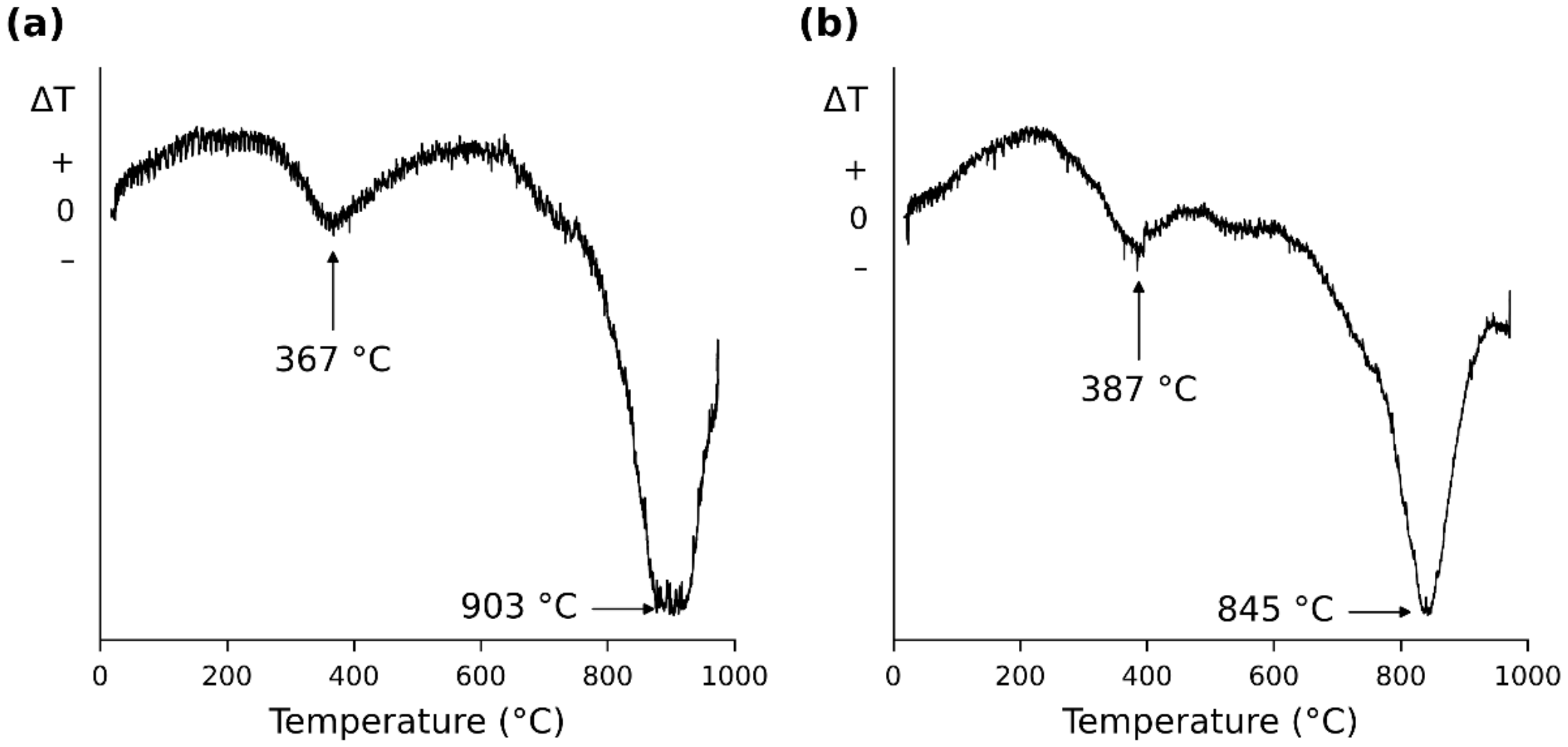

**Fig. 8.** DTA curves for the decomposition of $Ti_{0.3}Zr_{0.3}Hf_{0.2}Sc_{0.2}H_{1.85}$ (a) and $Ti_{0.33}Zr_{0.33}Hf_{0.29}Sc_{0.05}H_{1.97}$ (b) hydrides.

The thermal decomposition behavior of the $Ti_{0.3}Zr_{0.3}Hf_{0.2}Sc_{0.2}H_{1.85}$ and $Ti_{0.33}Zr_{0.33}Hf_{0.29}Sc_{0.05}H_{1.97}$ hydrides was investigated by DTA. The decomposition of the constituent binary hydrides occurs over characteristic temperature ranges, with $TiH_2$, $ZrH_2$, $HfH_{2.13}$, and $ScH_{1.65}$ exhibiting endothermic effects at the temperatures listed in Table 1. The $Ti_{0.3}Zr_{0.3}Hf_{0.2}Sc_{0.2}H_{1.85}$ hydride exhibited two endothermic effects at 367 and 903°C (Figure 8a), whereas $Ti_{0.33}Zr_{0.33}Hf_{0.29}Sc_{0.05}H_{1.97}$ exhibited effects at 387 and 845°C (Figure 8b). The decomposition temperatures of the multicomponent hydrides are comparable to those of the corresponding binary hydrides $TiH_2$, $ZrH_2$, $HfH_{2.13}$ and $ScH_{1.65}$, indicating similar thermal decomposition behavior over the investigated temperature range.

**Table 3. Characteristics of the synthesized hydrides of alloys**

| Chemical composition | Hydrogen pressure, MPa | $T_{comb}$, °C | Phase | Lattice parameters, nm | H content, wt.% | $T_{diss}$, °C |
|---|---|---|---|---|---|---|
| $Ti_{0.3}Zr_{0.3}Hf_{0.2}Sc_{0.2}H_{1.85}$ | 2.0(04) | 650(10) | BCT | $a$=0.33927(14)<br>$c$=0.4670(3) | 2.1(4) | 367(2),<br>903(4) |
| | | | FCC | $a$= 0.46083(13) | | |
| $Ti_{0.33}Zr_{0.33}Hf_{0.29}Sc_{0.05}H_{1.97}$ | 2.0(04) | 630(9) | BCT | $a$=0.34097(7)<br>$c$=0.44592(12) | 1.95(4) | 387(2),<br>845(4) |
| | | | FCC | $a$= 0.462617(18) | | |

### 3.6 Hardness measurements

The Vickers hardness of the synthesized alloys was measured under a 2 kgf load with a dwell time of 13 s. The mean hardness values were 246.0 ± 19.7 HV for the alloy containing 20 at.% Sc and 236.1 ± 16.9 HV for the alloy containing 5 at.% Sc, based on ten measurements for each composition. The higher-Sc alloy exhibited a slightly higher mean hardness, although the difference was modest compared with the scatter of the measurements. Thus, the results indicate comparable hardness values for the two alloys under the investigated conditions.

## 4. CONCLUSIONS

$Ti_{0.3}Zr_{0.3}Hf_{0.2}Sc_{0.2}$ and $Ti_{0.33}Zr_{0.33}Hf_{0.29}Sc_{0.05}$ medium-entropy alloys were synthesized for the first time by the Hydride Cycle method and subsequently hydrogenated in SHS mode. Both compositions predominantly exhibited a single-phase α solid solution with an HCP structure after solid-state synthesis, without a melting step.

The processing conditions had a limited effect on phase formation. Variation of the pressing force did not change the identified phase composition but affected densification, with a maximum relative density of approximately 97%. The single-phase HCP structure was obtained at 1000°C with a holding time of 60 min.

SEM–EDS revealed local compositional inhomogeneities, while micro-CT showed a lower pore volume fraction in the alloy containing 20 at.% Sc than in the alloy containing 5 at.% Sc, 7.8 and 14.4 vol.%, respectively. The two alloys exhibited comparable Vickers hardness values.

The compact alloys could be directly hydrogenated by SHS without prior crushing or mechanical treatment, forming hydrogen-rich hydrides with hydrogen-to-metal atomic ratios of 1.85 and 1.97. Hydrogenation led to the formation of FCC and BCT hydride phases and relative to the initial HCP structure. Hydrogenation–dehydrogenation cycling restored the initial $\alpha$ structure, demonstrating reversible structural changes.

Partial substitution of Hf by Sc affected the phase formation in the Ti–Zr–Hf system. Replacing 5 at.% Hf by Sc resulted in formation of the $\alpha$-phase without detectable formation of the $\omega$-phase, indicating that a relatively small Sc addition can shift the phase boundary between the $\alpha + \omega$ and single-phase $\alpha$ regions. This behavior can be interpreted in terms of changes in atomic ordering and configurational entropy.

The Hydride Cycle method provides a solid-state route for the synthesis of Ti–Zr–Hf–Sc alloys, while SHS enables their hydrogenation. The use of hydrides as reactive precursors allows alloy formation by solid-state diffusion at temperatures below those required for conventional melting of the constituent metals.

## Statements and Declarations

### Ethical considerations

Ethical approval was not required. This work does not involve studies with human participants, their data or biological materials, or animals.

### Consent to participate

Not applicable.

### Consent for publication

Not applicable.

### Declaration of conflicting interest

The authors declared no potential conflicts of interest with respect to the research, authorship, and/or publication of this article.

### Funding statement

Funding information is provided on the separate title page.

### Data availability

The data supporting the findings of this study are available from the corresponding author upon reasonable request.

# REFERENCES

1. Leyens C and Peters M (eds). Titanium and Titanium Alloys: Fundamentals and Applications. Weinheim: Wiley-VCH, 2003. DOI: 10.1002/3527602119

2. Peters M, Kumpfert J, Ward CH, et al. Titanium alloys for aerospace applications. Adv Eng Mater 2003; 5: 419–427. DOI: 10.1002/adem.200310095

3. Banerjee D and Williams JC. Perspectives on titanium science and technology. Acta Mater 2013; 61: 844–879. DOI: 10.1016/j.actamat.2012.10.043

4. Eylon D, Fujishiro S, Postans PJ, et al. High-temperature titanium alloys—a review. JOM 1984; 36: 55–62. DOI: 10.1007/BF03338617

5. Nicholson JW. Titanium alloys for dental implants: a review. Prosthesis 2020; 2: 100–116. DOI: 10.3390/prosthesis2020011

6. Glasscott MW. Classifying and benchmarking high-entropy alloys and associated materials for electrocatalysis: a brief review of best practices. Curr Opin Electrochem 2022; 34: 100976. DOI: 10.1016/j.coelec.2022.100976

7. George EP, Raabe D and Ritchie RO. High-entropy alloys. Nat Rev Mater 2019; 4: 515–534. DOI: 10.1038/s41578-019-0121-4

8. Miracle DB and Senkov ON. A critical review of high entropy alloys and related concepts. Acta Mater 2017; 122: 448–511. DOI: 10.1016/j.actamat.2016.08.081

9. Cheng CY, Yang YC, Zhong YZ, et al. Physical metallurgy of concentrated solid solutions from low-entropy to high-entropy alloys. Curr Opin Solid State Mater Sci 2017; 21: 299–311. DOI: 10.1016/j.cossms.2017.09.002

10. Wang W, Yang K, Wang Q, et al. Novel Ti-Zr-Hf-Nb-Fe refractory high-entropy alloys for potential biomedical applications. J Alloys Compd 2022; 906: 164383. DOI: 10.1016/j.jallcom.2022.164383

11. Gačnik D, Jelen A, Vrtnik S, et al. Superconductivity in high-entropy and medium-entropy alloys from the Ti-Zr-Nb-Sn-Hf-Ta system. In: Caballero FG (ed) Encyclopedia of Materials: Metals and Alloys. Oxford: Elsevier, 2022, pp.500–510. DOI: 10.1016/B978-0-12-803581-8.11773-4

12. Hirscher M, Yartys VA, Baricco M, et al. Materials for hydrogen-based energy storage—past, recent progress and future outlook. J Alloys Compd 2020; 827: 153548. DOI: 10.1016/j.jallcom.2019.153548

13. Bellosta von Colbe J, Ares JR, Barale J, et al. Application of hydrides in hydrogen storage and compression: achievements, outlook and perspectives. Int J Hydrogen Energy 2019; 44: 7780–7808. DOI: 10.1016/j.ijhydene.2019.01.104

14. Huang S, Cheng J, Liu L, et al. Thermo-elastic behavior of hexagonal Sc–Ti–Zr–Hf high-entropy alloys. J Phys D Appl Phys 2022; 55: 235302. DOI: 10.1088/1361-6463/ac50ce

15. Uporov S, Estemirova SKh, Bykov VA, et al. A single-phase ScTiZrHf high-entropy alloy with thermally stable hexagonal close-packed structure. Intermetallics 2020; 122: 106802. DOI: 10.1016/j.intermet.2020.106802

16. Meng H, Duan JM, Chen XT, et al. Influence of local lattice distortion on elastic properties of hexagonal close-packed TiZrHf and TiZrHfSc refractory alloys. Phys Status Solidi B 2021; 258: 2100025. DOI: 10.1002/pssb.202100025

17. Liu Y and Zheng G. First-principles calculation and kink-dislocation dynamics simulation on dislocation plasticity in TiZr-based concentrated solid-solution alloys. Metals 2023; 13: 351. DOI: 10.3390/met13020351

18. Huang T, Jiang H, Lu Y, et al. Effect of Sc and Y addition on the microstructure and properties of HCP-structured high-entropy alloys. Appl Phys A 2019; 125: 180. DOI: 10.1007/s00339-019-2484-1

19. Swainson IP, Dolukanyan SK, Aleksanyan AG, et al. Omega-phase in Ti-Hf-Zr alloys produced by the hydride-cycle method. Can J Phys 2010; 88: 741–749. DOI: 10.1139/P10-025

20. Bo H, You LC, Cheng R, et al. Novel Al-Sc-Ti-Zr multi-principal element alloys with outstanding mechanical properties. Mater Charact 2024; 209: 113730. DOI: 10.1016/j.matchar.2024.113730

21. Hotta H, Abe M, Kuji T, et al. Synthesis of Ti–Fe alloys by mechanical alloying. J Alloys Compd 2007; 439: 221–226. DOI: 10.1016/j.jallcom.2006.05.137

22. Gong B, Liu F, Zhu J, et al. Effects of Sc, Ti, Hf, V, Nb and Ta doping on the properties of ZrNiSn alloys. J Mater Sci 2019; 54: 10325–10334. DOI: 10.1007/s10853-019-03623-4

23. Dolukhanyan SK, Aleksanyan AG, Ter-Galstyan OP, et al. The peculiarities of formation of alloys structure in the system Ti-Zr-Hf-H. In: Baranowski B, Zaginaichenko SYu, Schur DV, et al. (eds) Carbon Nanomaterials in Clean Energy Hydrogen Systems. Dordrecht: Springer, 2008, pp.733–741. DOI: 10.1007/978-1-4020-8898-8_92

24. Mayilyan DG. Investigation of alloys formation from binary hydrides in Zr-Hf system. In: Baranowski B, Zaginaichenko SYu, Schur DV, et al. (eds) Carbon Nanomaterials in Clean Energy Hydrogen Systems. Dordrecht: Springer, 2008, pp.779–782. DOI: 10.1007/978-1-4020-8898-8_97

25. Aleksanyan AG, Mayilyan DG, Dolukhanyan SK, et al. Formation of triple alloys and their hydrides in the Ti-Zr-Hf-H system. Int J Self-Propag High-Temp Synth 2010; 19: 34–39. DOI: 10.3103/S1061386210010061

26. Mayilyan DG and Aleksanyan AG. Synthesis of TiZrHfVNb multi-principal element alloy using SHS hydrides by “Hydride Cycle” method. Int J Self-Propag High-Temp Synth 2022; 31: 268–272. DOI: 10.3103/S1061386222050053

27. Mayilyan D and Aleksanyan A. Formation of Ti–3Al–2.5V alloy by hydride cycle method. Russ J Phys Chem B 2023; 17: 1177–1182. DOI: 10.1134/S199079312305007X

28. Mayilyan D and Aleksanyan A. Synthesis of Ti–5Al–2.5Fe alloy and its hydride by HC and SHS methods. Int J Self-Propag High-Temp Synth 2023; 32: 264–270. DOI: 10.3103/S1061386223040088